\documentclass[aps,prl,longbibliography,showpacs,twocolumn,superscriptaddress]{revtex4-2}
\usepackage{amsmath,amssymb,amsfonts,bm}
\usepackage{booktabs}
\usepackage{braket}
\usepackage{graphicx}
\usepackage{epstopdf}
\usepackage{dcolumn}
\usepackage{mathrsfs}
\usepackage{bbold}
\usepackage{dsfont}
\usepackage{float}
\usepackage{soul}
\usepackage[colorlinks=true,linkcolor=blue,citecolor=blue, urlcolor=blue,bookmarks=false]{hyperref}
\usepackage{amsbsy}
\usepackage{stmaryrd}
\usepackage{babel}
\usepackage{tgtermes}
\usepackage{multirow}
\usepackage[title,titletoc]{appendix}

\begin{document}

\title{Floquet Unconventional Magnetism: A New Frontier for Light-Controlled Spintronics}

\author{Da-Shuai Ma}
\email{mads@cqu.edu.cn}
\affiliation{Institute for Structure and Function $\&$ Department of Physics $\&$ Chongqing Key Laboratory for Strongly Coupled Physics, Chongqing University, Chongqing 400044, People's Republic of China}
\affiliation{Center of Quantum materials and devices, Chongqing University, Chongqing 400044, People's Republic of China}

\author{Shengpu Huang}
\affiliation{Institute for Structure and Function $\&$ Department of Physics $\&$ Chongqing Key Laboratory for Strongly Coupled Physics, Chongqing University, Chongqing 400044, People's Republic of China}
\affiliation{Center of Quantum materials and devices, Chongqing University, Chongqing 400044, People's Republic of China}
\author{Dong-Hui Xu}
\affiliation{Institute for Structure and Function $\&$ Department of Physics $\&$ Chongqing Key Laboratory for Strongly Coupled Physics, Chongqing University, Chongqing 400044, People's Republic of China}
\affiliation{Center of Quantum materials and devices, Chongqing University, Chongqing 400044, People's Republic of China}

\author{Rui Wang}
\email{rcwang@cqu.edu.cn}
\affiliation{Institute for Structure and Function $\&$ Department of Physics $\&$ Chongqing Key Laboratory for Strongly Coupled Physics, Chongqing University, Chongqing 400044, People's Republic of China}
\affiliation{Center of Quantum materials and devices, Chongqing University, Chongqing 400044, People's Republic of China}
\affiliation{State Key Laboratory of Mechanical Transmission for Advanced Equipment, Chongqing University, Chongqing 400044, People's Republic of China}

\maketitle

Spintronics, which utilizes electron charge and spin, represents a promising route for low-power, high-speed, and non-volatile information processing beyond traditional electronics~\cite{Baltz2018_RMP90, Jungwirth2016_NN11}. 
Achieving these advanced functionalities relies on magnetic materials that efficiently generate, manipulate, and detect spin-polarized states. 
Conventional magnetism encompasses ferromagnetism (FM) and antiferromagnetism (AFM), both offering distinct advantages alongside practical constraints. 
While ferromagnets (FMs) allow straightforward spin readout via net magnetization, they generate substantial stray fields causing dipolar crosstalk in high-density devices, and their spin precession speeds remain bounded within the gigahertz range. 
In contrast, antiferromagnets (AFMs) provide net-zero magnetization, self-compensation, and terahertz spin dynamics, making them robust against external magnetic perturbations. 
However, combined parity-time ($\mathcal{PT}$) or time-reversal-translation ($\mathcal{T}\boldsymbol{\tau}$) symmetries lock electronic bands into spin-degenerate states, severely limiting read-write efficiency. Here, $\mathcal{P}$, $\mathcal{T}$, and $\boldsymbol{\tau}$ denote spatial inversion, time reversal, and fractional lattice translation, respectively.
Consequently, exploring unconventional magnetic phases combining compensated structures with momentum-dependent spin splitting has attracted substantial interest.

One prominent unconventional magnetic phase is altermagnetism, which comprises collinear compensated materials hosting non-relativistic, even-parity spin splitting ($d$-, $g$-, or $i$-wave)~\cite{Smejkal2022_PRX12_SpinGroup, Smejkal2022_PRX12_AM}. 
While this emerging phase has spurred extensive research, the study of odd-parity magnetism, such as $p$-wave magnetism, remains in its infancy. Nonetheless, recent landmark experiments in noncollinear spin-spiral and helical configurations have begun to reveal odd-parity, non-relativistic spin splitting~\cite{Song2025_Nature642, Yamada2025_Nature646}.
Fundamentally, both magnetic phases are governed by symmetries described within spin group theory~\cite{Liu2022_PRX12}. 
Although spin group theory restricts collinear compensated magnets to conventional ferromagnetism, antiferromagnetism, and altermagnetism, generating odd-parity splitting has traditionally relied on noncollinear structures.
Compared to such noncollinear systems, collinear compensated platforms offer superior structural stability, higher magnetic transition temperatures, and easier experimental access. 
Therefore, establishing alternative pathways to realize unconventional compensated states, particularly odd-parity magnetism, in collinear and spin-orbit coupling free platforms represents a crucial scientific objective.

\begin{figure*}[t]
\centering
\includegraphics[width=0.95\linewidth]{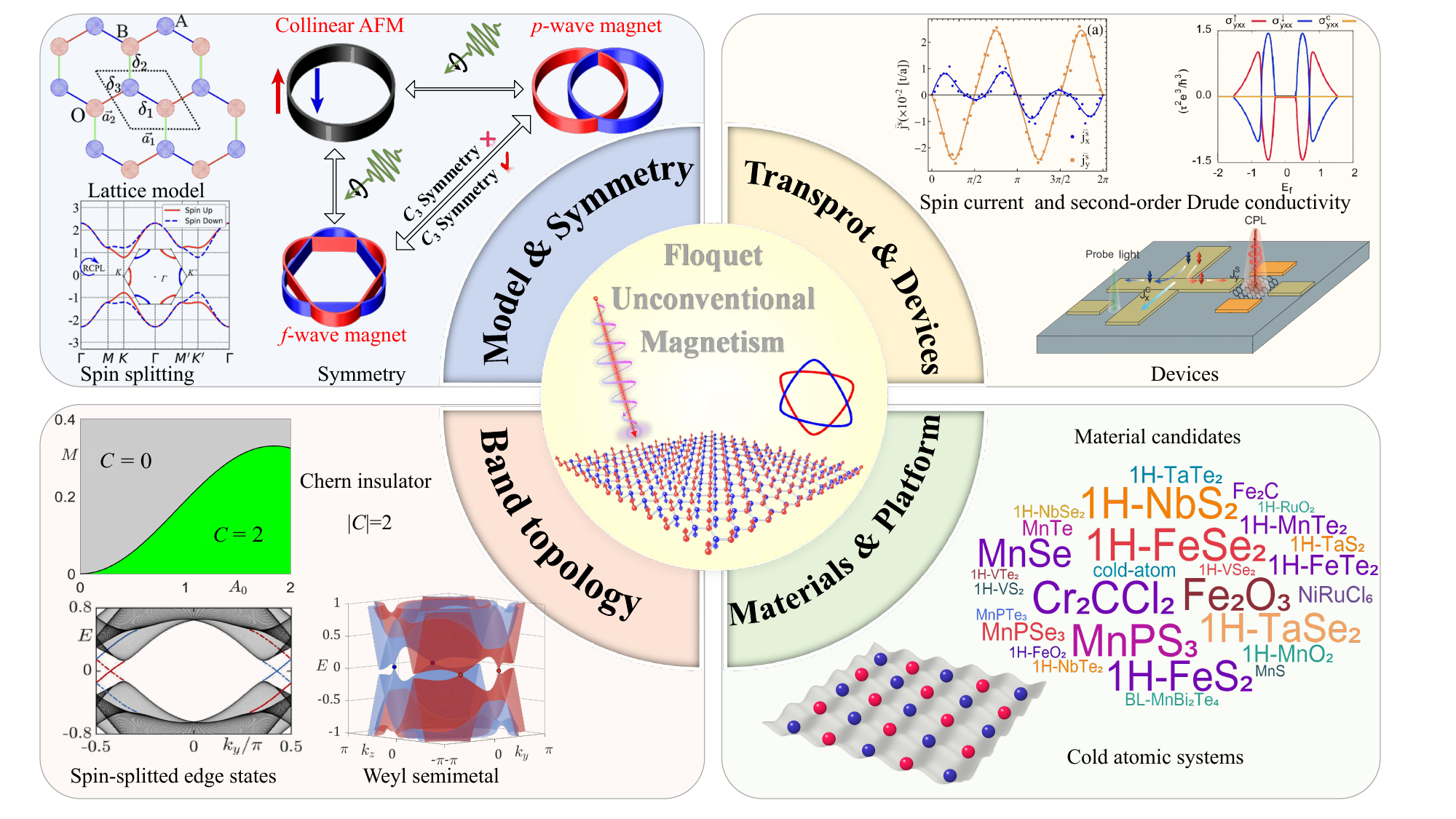}
\caption{\label{fig:fig1}
Schematic illustration of the physical framework, material platforms, and non-equilibrium applications of Floquet unconventional magnetism~\cite{Huang2026_PRL126703, Zhu2026_PRL126704, Li2026_PRL166701, Liu2026_PRB060409}. The four panels represent: (top-left) model symmetries and light-driven $f$-to-$p$-wave transitions; (top-right) non-equilibrium transport signatures and pump-probe device setups; (bottom-left) driven topological phases including Chern insulators and Weyl semimetals; and (bottom-right) representative material candidates alongside cold-atom quantum emulators.
} 
\end{figure*}

Going beyond static equilibrium, Floquet engineering has emerged as a versatile method to tailor quantum states via time-periodic light. This dynamic approach enables novel quantum phases and emergent phenomena without static counterparts, a paradigm validated by recent experiments~\cite{Wang2013_Science342,Merboldt2025_NP21}.
When applied to collinear compensated systems, this tunable scheme dynamically generates ``Floquet unconventional magnetism''.
Pioneering theoretical studies have recently laid the physical foundations for this emerging field~\cite{Huang2026_PRL126703, Zhu2026_PRL126704, Li2026_PRL166701, Liu2026_PRB060409}. 
Building upon these insights, we synthesize their predicted symmetry-breaking mechanisms, establishing a unified picture for generating collinear odd-parity ($p$- and $f$-wave) states. 
Unlike equilibrium magnetism, Floquet unconventional magnetism refers to a periodically driven electronic state, classified via the Floquet effective Hamiltonian rather than as a fully established nonequilibrium steady state, in which odd-in-$\bm{k}$ non-relativistic spin splitting is dynamically induced with zero net magnetization.
We outline how these light-driven phases manifest in material candidates, particularly two-dimensional van der Waals antiferromagnets, and discuss how crystalline strain and light polarization tune their symmetries. 
Furthermore, we summarize their non-equilibrium transport signatures and topological phases, including pure spin currents, the non-relativistic Edelstein effect, and Floquet antiferromagnetic Chern insulators. 
Finally, we offer our perspective on key material, spectroscopic, and simulation challenges, suggesting strategies to realize Floquet unconventional magnetism in next-generation spintronics (Fig.~\ref{fig:fig1}).

To explore Floquet unconventional magnetism, recent theoretical studies have focused on a 2D honeycomb lattice model composed of spinful $s$-orbitals.
This prototypical system possesses conventional collinear antiferromagnetism, exhibiting complete spin degeneracy protected by $\mathcal{PT}$ symmetry.
By incorporating circularly polarized light (CPL) driving via the Peierls substitution with vector potential $\mathbf{A}(t) = A_0(\cos \omega t, \eta \sin \omega t, 0)$, the zeroth-order effective Hamiltonian remains spin-degenerate, whereas the first-order Floquet commutator yields an effective dynamic spin-splitting term $\omega H'(\bm{k}) = f(\bm{k})\sigma_0\tau_z$. Here, $\sigma_0$ and $\tau_z$ represent the identity and sublattice Pauli matrices, and the form factor is defined as $f(\bm{k}) = 8\sqrt{3}\eta J_1^2 t_{NN}^2 \prod_i \sin(k'_i/2)$, where $\eta = \pm 1$ is light chirality, $J_1$ is the first-order Bessel function of the first kind, $t_{NN}$ is nearest-neighbor hopping, and $k'_i$ are defined as $[k'_1, k'_2, k'_3] = [k_1, k_2, k_1 + k_2]$ under reciprocal basis $\bm{k} = k_1\bm{b}_1 + k_2\bm{b}_2$.

The resulting quasienergy spectrum $E_{s}(\bm{k})$ reveals several key physical features of this driven state.
First, spin degeneracy is strictly preserved along high-symmetry lines ($k'_i = 0$) where the effective spin-splitting field vanishes ($H' \equiv \boldsymbol{0}$). 
Second, the quasienergy bands satisfy the non-equilibrium odd-parity relation $E_{s}(\bm{k}) = E_{-s}(-\bm{k})$, guaranteeing zero net magnetization while lifting spin degeneracy. 
Third, the spin texture preserves $\mathcal{C}_{3z}$ crystal rotation symmetry, locking the Fermi surface into an $f$-wave configuration. 
Lastly, the sublattice matrix $\tau_z$ indicates that the spin-splitting originates from the opposite dynamical response of the two sublattices to CPL, providing a robust, SOC-free route to realize collinear odd-parity magnetism (Fig.~\ref{fig:fig1}, top-left).

While easily realized in simple models, uncovering the symmetry-protection mechanisms governing Floquet unconventional magnetism is of crucial importance, and has been addressed by several key studies~\cite{Huang2026_PRL126703, Zhu2026_PRL126704,  Liu2026_PRB060409}. 
Within the spin-group framework, collinear spin degeneracy is protected by two symmetry classes:  type-I $\left[ \mathcal{C}_{2}\parallel \mathcal{O}'\right]$ (where $\mathcal{O}' \in \{\boldsymbol{\tau}, \mathcal{M}_z\}$) and type-II  $\left[ \mathcal{C}_{2}\parallel \mathcal{O}''\right]$  (where $\mathcal{O}'' \in \{\mathcal{P}, \mathcal{C}_{2z}\}$). 
Under CPL driving, the antiunitary time-reversal-related symmetry $[\mathcal{O}''\mathcal{T}]$ is broken while $\left[ \mathcal{C}_{2}\parallel \mathcal{O}'\right]$ remains intact. 
Consequently, type-I systems remain spin-degenerate, whereas type-II systems undergo odd-parity spin splitting satisfying $E_s(\bm{k}) = E_{-s}(-\bm{k})$. 
Specifically, the light-driven honeycomb lattice preserves $\left[\mathcal{C}_2 \parallel \mathcal{C}_{6z}\right]$ symmetry, dynamically generating a six-fold symmetric $f$-wave altermagnetic phase. 

To reduce symmetry from the high-symmetry $f$-wave state to a lower-order $p$-wave configuration, the three-fold or six-fold rotational symmetries of the crystal or the driving light must be broken~\cite{Huang2026_PRL126703, Zhu2026_PRL126704,  Liu2026_PRB060409}.
Spatially, this is achieved by applying uniaxial strain, employing low-symmetry rhombic lattices, or introducing structural dimerization, which restricts the spin-group symmetry to $\left[\mathcal{C}_2 \parallel \mathcal{P}\right]$ or $\left[\mathcal{C}_2 \parallel \mathcal{C}_{2z}\right]$ and collapses the six-fold nodal lines into a two-fold $p$-wave pattern. 
Alternatively, this symmetry reduction can be driven purely optically by replacing isotropic CPL with elliptically polarized or bicircular light, where optical anisotropy tailors the system response. 
This coordinated control over both lattice and optical degrees of freedom highlights the remarkable dynamic tunability of collinear odd-parity magnetism, providing a versatile platform for next-generation spintronics.


To bridge the gap to physical reality, identifying realistic material candidates is of paramount importance. 
Monolayer $\mathrm{MnPSe}_3$ and $\mathrm{MnPS}_3$~\cite{Huang2026_PRL126703,Zhu2026_PRL126704}, hosting N\'{e}el-type collinear antiferromagnetic order, were first recognized to realize Floquet unconventional magnetism.
Subsequent screenings identified collinear antiferromagnets with higher transition temperatures, such as $\text{Fe}_2\text{C}$ and $\text{Fe}_2\text{O}_3$, as promising candidates, while symmetry analysis further extends this paradigm to van der Waals multilayers like bilayer 1H-$\text{MnO}_2$ and heterobilayer $\text{NiRuCl}_6$. 
Under CPL, these spin-degenerate energy spectra are predicted to split with distinct $f$-wave characteristics. 
These experimentally synthesized material systems possess well-documented ground-state magnetic configurations, cleavage energies, and spectroscopic baselines. 
This abundant materials foundation establishes a promising and feasible starting point for physical validation, bypassing the uncertainties of novel material synthesis (Fig.~\ref{fig:fig1}, bottom-right). 
Cold-atom optical lattices offer a highly controllable simulation platform free of solid-state defects, as demonstrated by the realization of Floquet topological models with ultracold fermions~\cite{Liu2026_PRB060409}. 
Here, standing-wave lasers precisely modulate dimerized potentials while Feshbach resonance tunes on-site interactions, providing a clean experimental environment to simulate dynamic collinear odd-parity magnetism (Fig.~\ref{fig:fig1}, bottom-right).


Under time-periodic CPL driving, these spin-degenerate collinear antiferromagnets not only realize unconventional magnetism but also exhibit a rich band topology (Fig.~\ref{fig:fig1}, bottom-left)~\cite{Zhu2026_PRL126704, Liu2026_PRB060409}. 
Both CPL-driven hexagonal collinear antiferromagnets and dimerized square lattices are predicted to undergo topological phase transitions. 
Specifically, periodic CPL driving induces a band gap-closing and reopening process, yielding $|C| = 2$ Floquet Chern bands that can support a quantized anomalous Hall conductivity of $\pm 2e^2/h$ conditional on appropriate nonequilibrium occupations and relaxation dynamics. 
Strikingly, the resulting chiral edge states inherit the bulk's anisotropic spin splitting, forming split spin-up and spin-down channels. 
This spin-split bulk-edge correspondence provides richer mechanisms for modulating the transport properties of the system. 
Recent studies have shown that spin-valley-momentum-locked dual protection in equilibrium altermagnets enhances the controllability of band topology~\cite{Chen2026_arXiv}. Exploring whether analogous valley-contrasting mechanisms can be realized in periodically driven Floquet unconventional magnets remains an intriguing direction for future opto-valleytronic research, though their applicability remains to be established.
Further, stacking these driven dimerized layers provides a viable route to realize three-dimensional $p$-wave altermagnetic Weyl semimetals~\cite{Liu2026_PRB060409}, offering a promising platform for investigating non-equilibrium topological transport.


Beyond these topological signatures, Floquet unconventional magnetism also exhibits transport properties distinct from those of conventional magnetism, introducing alternative avenues for spin manipulation under non-equilibrium conditions (Fig.~\ref{fig:fig1}, top-right). 
A key consequence is the generation of pure spin currents without relativistic spin-orbit coupling (SOC)~\cite{Li2026_PRL166701}. 
Under CPL driving, the dual symmetry of the hexagonal model coupled to a bosonic phonon bath restricts the spin-up and spin-down currents to be equal in magnitude but opposite in direction, yielding a steady-state pure spin current defined as $\bar{\mathbf{j}}^s = \bar{\mathbf{j}}^{\uparrow} - \bar{\mathbf{j}}^{\downarrow}$ with vanishing net charge transport. 
This provides a viable pathway toward pure spin transport free of ohmic charge-current dissipation.
Additionally, coupling the system to asymmetric electrodes breaks this dual symmetry, inducing a steady-state net spin accumulation without SOC, which represents a non-relativistic realization of the Edelstein effect. 

Beyond linear transport, Floquet unconventional magnetism supports second-order nonlinear responses, where the spin-dependent second-order Drude conductivity satisfies $\sigma_{ijl}^{\uparrow} = -\sigma_{ijl}^{\downarrow}$ under $\left[\mathcal{C}_2 \parallel \mathcal{P}\right]$ symmetry~\cite{Zhu2026_PRL126704}.
To verify this transport signature, a practical experimental setup based on the pump-probe technique can be designed, where a longitudinal dc bias voltage $V_x$ applied to the driven sample generates a transverse, second-order pure spin current $J_y^s \propto V_x^2$~\cite{Zhu2026_PRL126704}. 
In a typical heterostructure, this transverse spin current is injected into an adjacent heavy-metal layer with strong spin-orbit coupling, converting via the inverse spin Hall effect into an ultrafast charge current $J_x^c \propto V_x^2$ that is subsequently detected via a time-delayed probe beam (Fig.~\ref{fig:fig1}, top-right). 
This ultrafast, non-equilibrium current signature not only serves as a direct transport fingerprint of the Floquet unconventional magnetism but also suggests potential applications in high-frequency optoelectronic rectifiers. Collectively, these robust transport and material characteristics demonstrate that Floquet unconventional magnetism provides key physical references and theoretical foundations for designing controllable, low-power spintronic devices.
While non-driven unconventional magnets excel in compatibility with static integrated circuits, Floquet-driven systems offer superior flexibility in manipulating spin polarization, band topology, and transport properties in non-equilibrium states.


To translate these theoretical concepts into physical reality, we outline a pragmatic roadmap spanning material screening, spectroscopic detection, and quantum emulation. 
First, ensuring magnetic and thermal stability under intense laser exposure requires prioritizing collinear antiferromagnets with high transition temperatures, such as $\text{Fe}_2\text{C}$ and $\text{Fe}_2\text{O}_3$~\cite{Huang2026_PRL126703}. 
To mitigate laser-induced heating, the driving field should operate in the high-frequency off-resonant regime, where inelastic absorption is suppressed while coherent Floquet dressing is preserved~\cite{Huang2026_PRL126703,Li2026_PRL166701}, although higher frequencies simultaneously attenuate the first-order splitting ($\propto t_{NN}^2/\hbar\omega$ at fixed dimensionless driving amplitude). 
For direct observation of the transient spin-split bands, spin- and time-resolved angle-resolved photoemission spectroscopy (tr-ARPES) stands out as the most capable tool~\cite{Huang2026_PRL126703,Zhu2026_PRL126704}. 
As an illustrative benchmark from Floquet experiments on graphene~\cite{Zhu2026_PRL126704}, mid-infrared pumping ($\hbar\omega = 0.65$~eV, $E \approx 3$~MV/cm) illustrates accessible driving scales, whereas realistic splitting magnitudes, heating rates, and lifetimes in specific magnetic materials warrant dedicated future studies. 
Beyond solid-state crystals, cold-atom optical lattices offer a pristine, defect-free platform to emulate and control this dynamic magnetism~\cite{Liu2026_PRB060409}. 

In addition to the aforementioned regimes, exploring Floquet unconventional magnetism in three-dimensional (3D) systems and non-equilibrium superconducting platforms represents two highly compelling frontiers. For 3D systems, extended spatial symmetries can enrich the non-equilibrium phase diagram and stabilize mixed-parity spin splittings beyond standard wave patterns. However, finite optical penetration depths restrict light-driven Floquet states primarily to near-surface regions rather than true bulk volumes. On the other hand, recent studies based on effective models indicate that proximitizing unconventional magnets possessing $d$-wave or $p$-wave parities with conventional $s$-wave superconductors can induce exotic spin-triplet pairing correlations. Here, Floquet unconventional magnetism provides an ideal platform to dynamically engineer and control such non-equilibrium superconducting states~\cite{Fu2026_PRL066703}.

Despite these promising theoretical prospects, experimentally realizing Floquet unconventional magnetism, and even extending this theoretical framework to opto-spintronic device applications, still faces several critical challenges. First, under periodic optical driving, electrons are excited into highly non-equilibrium distributions. Defining and detecting this transient electron occupancy remains theoretically and experimentally elusive, making the predicted non-equilibrium transport properties particularly difficult to measure. Additionally, managing laser-induced thermal heating remains critical, as localized temperature spikes can exceed the Néel temperature of 2D candidates, melting the collinear antiferromagnetic parent order. Second, although time-resolved ARPES has successfully mapped Floquet bands in non-magnetic materials like graphene, black phosphorus, and topological insulators, observing Floquet states in magnetic systems has not yet been reported. To overcome the bottleneck of fast decoherence driven by complex spin-phonon and multi-body interactions in antiferromagnets, we suggest utilizing sub-10-femtosecond probe pulses to capture the transient states before phase relaxation occurs. Third, there are currently no reported candidate materials that natively host intrinsic $p$-wave Floquet unconventional magnetism. While applying substantial mechanical strain to hexagonal templates remains a major fabrication challenge under ultrafast laser setups, we envision that transferring 2D antiferromagnets onto piezoelectric substrates or exploiting substrate-mismatch epitaxy could offer dynamic and non-volatile strain tuning under optical excitation. 
Furthermore, distinguishing weak second-order spin currents from conventional light-induced responses (such as photogalvanic, nonlinear Hall, thermoelectric, and inverse Faraday effects) remains challenging. Combining momentum-resolved tr-ARPES (odd-in-$\bm{k}$ splitting versus uniform inverse Faraday magnetization) with quadratic bias scaling ($\propto V_x^2$), light-helicity reversal ($\eta = \pm 1$), and heavy-metal ISHE sign-reversal controls offers promising routes to isolate these signatures. 
Even in highly controllable cold-atom quantum simulators, cooling fermions below the spin-exchange temperature to stabilize collinear antiferromagnetism represents an outstanding technical limit, where implementing advanced entropy-redistribution schemes could soon play a decisive role. Addressing these material, spectroscopic, and simulation challenges is essential. Overcoming these hurdles will not only demonstrate these dynamic phenomena but also establish Floquet unconventional magnetism as a robust platform for next-generation, high-speed spintronic technologies.

This work was supported by National Key Research and Development Program of the Ministry of Science and Technology of China (Grant No. 2025YFA1411303), the National Natural Science Foundation of China (Grants No. 92365101, 12595330, 92565103, 12474151, 12547101), the Independent Research Project of State Key Laboratory of Mechanical Transmission for Advanced Equipment (SKLMT-ZZKT-2026Z12).



\bibliographystyle{elsarticle-num} 

\end{document}